\documentclass[11pt]{article}
\usepackage[T1]{fontenc}
\usepackage{lmodern}
\usepackage{microtype}
\usepackage[a4paper,margin=29mm]{geometry}
\usepackage{amsmath,amssymb,amsthm,mathtools}
\usepackage{needspace}
\usepackage[hidelinks,pdfusetitle]{hyperref}
\newtheorem{theorem}{Theorem}[section]
\newtheorem{lemma}[theorem]{Lemma}
\newtheorem{proposition}[theorem]{Proposition}
\newtheorem{corollary}[theorem]{Corollary}
\theoremstyle{remark}
\newtheorem{remark}[theorem]{Remark}
\newcommand{\RR}{\mathcal L}
\newcommand{\ev}{\operatorname{ev}}
\newcommand{\rk}{\operatorname{rank}}
\newcommand{\ord}{\operatorname{ord}}
\newcommand{\pole}{\operatorname{pole}}
\newcommand{\softO}{\widetilde O}
\newcommand{\poly}{\operatorname{poly}}

\newcommand{\PP}{P_\infty}
\newcommand{\m}{\mathfrak m}
\allowdisplaybreaks[2]
\title{Error Sensitive Decoding of AG Codes}
\author{Mingchao Li}
\date{}
\ifdefined\pdfinfoomitdate
\fi

\begin{document}
\maketitle
\begin{abstract}
We give Las Vegas unique and list decoders for one-point algebraic geometry
codes whose interpolation costs depend on the number of errors in the
received word. For unique decoding, a residual operator has rank at most
the number \(e\) of errors. A black-box kernel computation followed by
exact quotient recovery gives an expected cost of
\(\softO((e+1)T)+T_{\mathrm{frac}}\), where \(T\) measures
forward and inverse evaluation and their transposes, and
\(T_{\mathrm{frac}}\) is the exact quotient cost.
For Guruswami--Sudan list decoding, triangular elimination with split jet
maps gives a residual of rank at most \(e\binom{s+1}{2}\), where \(s\) is
the multiplicity and \(e\) is the distance to the code. The resulting cost
is \(\softO(\poly(s,\ell)(e+1)T)+T_{\mathrm{root}}\), where \(\ell\) is the
interpolation degree in the message variable. Here \(T\) measures
forward evaluation, higher-order evaluation, and the associated
sections, kernel embeddings, and transposes. \(T_{\mathrm{root}}\)
includes recovery and verification of all message roots.
We realize the required
interfaces on maximal semi-grid \(C_{ab}\) codes and on effective
Galois-FFT towers over a rational bottom field with P4 at each step and
evaluation on complete split fibres. In these models, the exact quotient
cost is deterministic quasi-linear. The all-root cost is expected
quasi-linear in the code length for fixed interpolation parameters,
under the stated field-size assumptions. The algorithm handles
multiple and inseparable roots in arbitrary characteristic.
The full decoding cost retains its dependence on \(e+1\).
\end{abstract}

\section{Introduction}\label{sec:intro}

Algebraic geometry (AG) codes extend Reed--Solomon evaluation codes from
the rational function field to curves of positive genus. The basic
decoder of Skorobogatov and Vl\u{a}du\c{t} uses a locator and a key
equation \cite{SV}. The genus enters its guaranteed correction radius
through the existence of a nonzero locator. Subsequent work by Feng and
Rao and by Ehrhard developed methods for decoding to half the designed
distance, with the hypotheses of the respective algorithms
\cite{FengRao,Ehrhard}. For list decoding, Shokrollahi and Wasserman
extended Sudan's interpolation approach to AG codes \cite{SW}.
Guruswami and Sudan introduced multiplicity constraints to obtain
larger guaranteed decoding radii \cite{GS}. Their algorithm constructs
a nonzero bivariate certificate and then extracts every message
function that is a root, retaining those within the requested distance.

Fast AG list decoders use the module structure of interpolation. For
example, Beelen, Rosenkilde and Solomatov give a general algorithm with
cost \(\softO(s\ell^\omega\mu^{\omega-1}(n+g))\)
\cite{BRSdecode}, and Beelen and Neiger give a bound of
\(\softO(s^2\ell^{\omega-1}\mu^{\omega-1}(n+g)+\ell^\omega\mu^\omega)\)
\cite{BN}. Here \(\mu\) is a least positive nongap at an auxiliary place
and \(\omega\) is a matrix-multiplication exponent. Local root lifting
has also been used to replace function-field factorization in list
decoding \cite{AP,NRS}. These methods give a point of comparison for
costs governed by the interpolation parameters and the geometry of
the code.

We ask how the cost can depend on the received word through its
distance to the code. For unique decoding we work within the
genus-dependent radius \(\lfloor(n-m-g-1)/2\rfloor\), where \(m\) is
the message pole budget. Multiplication by the received word followed
by interpolation and projection gives an operator whose rank is at
most \(e\). This leads to a short randomized Krylov computation
followed by an exact quotient. For list decoding, the full
Guruswami--Sudan constraint matrix can have large rank even on a
codeword. We eliminate its lower certificate coefficients using
sections of the jet maps and keep the free variables in their kernels.
The resulting residual vanishes on a codeword and changes through at
most \(\binom{s+1}{2}\) coordinates per erroneous position.

We instantiate both frameworks on maximal semi-grid \(C_{ab}\) codes,
whose fast ordinary evaluation and interpolation were studied in
\cite{BRScab}, and on rational-bottom towers with the P4 structure of
Li et al.\ \cite{GFFT}. In both settings complete split fibres yield
high-order evaluation, its inverse on the appropriate quotient, and
exact arithmetic in enlarged pole windows. The decoders return
messages in Riemann--Roch coordinates. For fixed interpolation
parameters, the resulting expected cost on these families is
\(\softO((e+1)n)\). This bound is most useful for small \(e\).
At a linear number of errors it is quasi-quadratic.

Section~\ref{sec:background} gives the black-box kernel algorithm,
transposition, and the local algebra used by the decoders.
Section~\ref{sec:frameworks} proves the unique and list frameworks.
Sections~\ref{sec:cab} and~\ref{sec:gfft} give the \(C_{ab}\) and GFFT
applications, respectively.

\section{Background}\label{sec:background}

\subsection{One-point evaluation codes and jets}

Let \(k\) be a finite field of characteristic \(p\), let \(X/k\) be a
smooth, projective, geometrically integral curve of genus \(g\), and
let \(\PP,P_1,\ldots,P_n\) be distinct \(k\)-rational points. Set
\(D=P_1+\cdots+P_n\), \(L_v=\RR(v\PP)\) for \(v\ge 0\), and \(L_v=0\)
for \(v<0\). Put \(R=\bigcup_{v\ge 0}L_v\). For \(f\in R\setminus\{0\}\)
we write \(\pole(f)=-\ord_{\PP}(f)\).
The code \(C(D,m\PP)=\ev_D(L_m)\), with \(0\le m<n\), has designed
distance \(n-m\). A nonzero function in \(L_m\) vanishes at at most
\(m\) of the evaluation points. The same argument over a
constant extension applies to all pole and vanishing bounds below.
We use \(\dim\RR(A)\ge\deg A+1-g\) for any divisor \(A\).

Fix a uniformizer \(t_i\) at each \(P_i\). For \(d\ge 1\) the jet map
and its codomain are
\[
J_d(f)=\bigl(f\bmod t_i^d\bigr)_{i=1}^n,\qquad
\mathcal J_d=\prod_{i=1}^n k[t_i]/(t_i^d).
\]
The restriction of \(J_d\) to \(L_v\) has kernel \(\RR(v\PP-dD)\).
For a received word \(r\), multiplicity \(s\) at \((P_i,r_i)\) means
membership in \((t_i,Z-r_i)^s\) in the local polynomial ring.
Equivalently, every coefficient of \(t_i^aY^b\) with \(a+b<s\) in
\(P(r_i+Y)\) is zero. This formulation uses Hasse coefficients and
works in any characteristic.

We count field operations. The notation \(\softO\) suppresses
polylogarithmic factors in the relevant dimensions. We display explicit
parameter dependence on \(\log |k|\) when it is needed. Code-dependent
data, such as defining equations, split fibre coordinates, and fixed
local matrices when explicitly used, are independent of the received
word. The algebraic cost of finding a curve or a set of split fibres is
separate from the decoding costs.

\subsection{Eberly's rank-sensitive kernel computation and transposition}

Eberly developed rank-sensitive randomized black-box methods for
sampling from a matrix kernel \cite{Eberly}. We use the following
certified scalar version, based on diagonal preconditioning and
Wiedemann projection \cite{ChenEtAl,Wiedemann}. The certificate is
simply a nonzero vector annihilated by the original operator.

\begin{samepage}
\begin{lemma}[Adaptive black-box kernel computation]\label{lem:kernel}
Let \(M:k^u\to k^v\) have rank \(\rho<u\). Suppose applications of
\(M\) and \(M^{\mathsf T}\) cost at most \(W\), where \(W\ge u+v\).
Over a work field of size at least \(64(u+v+1)\), a Las Vegas algorithm
finds a nonzero kernel vector with \(O(\rho+1)\) expected black-box
applications and \(O((\rho+1)W)\) expected work-field operations, when
\(W\) is measured over that field. The algorithm chooses its budgets
adaptively.
\end{lemma}
\end{samepage}

\begin{proof}
Over the work field \(K\), choose independent invertible diagonal
matrices \(S\) and \(D_0\) and form the black-box operator
\(A=SM^{\mathsf T}D_0M\). The coefficient of \(x^{u-\rho}\)
in \(\det(xI-A)\), up to sign, is
\[
\sum_{|I|=|J|=\rho}\det(M[I,J])^2
 \prod_{j\in J} S_{jj}\prod_{i\in I}(D_0)_{ii}.
\]
By Cauchy--Binet its monomials are distinct, and one minor is nonzero.
The probability that it vanishes is at most \(2\rho/(|K|-1)\).
On the complementary event, the zero eigenvalue has algebraic
multiplicity \(u-\rho\). Since \(\rk A\le\rho\) and
\(\ker M\subseteq\ker A\), it has geometric multiplicity \(u-\rho\)
as well, and \(\ker A=\ker M\). The minimal polynomial is \(xh(x)\)
with \(h(0)\ne 0\) and \(\deg h\le\rho\). Hence \(h(A)/h(0)\)
is the projection onto \(\ker M\) along \(\operatorname{im} A\).
The rank-zero case is included with \(h=1\).

For independent uniform vectors \(a,b\), compute the scalar sequence
\(a^{\mathsf T}A^ib\). For each irreducible factor \(\phi\) of the
minimal polynomial \(\mu_A\), the condition
\((\mu_A/\phi)(A)b=0\) defines a proper subspace. If it is avoided,
the additional condition \(a^{\mathsf T}(\mu_A/\phi)(A)b=0\) has
probability \(1/|K|\). Consequently the scalar sequence has the full
minimal polynomial with probability at least
\(1-2(\rho+1)/|K|\) on the good preconditioning event. Given a budget
\(b_0\), take \(2b_0\) terms and compute their shortest recurrence by
Berlekamp--Massey. When \(b_0\ge \rho+1\), that recurrence gives
\(\mu_A\) on the good event. If the candidate recurrence polynomial
has the form \(xh\) with \(h(0)\ne0\), apply \(h(A)/h(0)\) to an
independent uniform vector and test the result using \(M\).
A correct projector gives a uniform kernel vector, which is nonzero
with probability at least \(1-1/|K|\).

Double the budget after an unsuccessful attempt, cap it at
\(\min(u,v+1)\), and resample all random inputs on each attempt.
A budget \(b_0\) costs \(O(b_0W)\), since ordinary scalar recurrence
synthesis costs \(O(b_0^2)\). From the first sufficient budget onward
each attempt fails with probability below \(1/4\).
The geometric growth of the budgets and the geometric tail of the
number of attempts give \(O((\rho+1)W)\) in expectation.
Each accepted output passes the original kernel test.
\end{proof}

One may take a constant extension \(K/k\) of degree
\(h=O(1+\log_{|k|}(u+v+1))\), with \(h=1\) if \(k\) is already large
enough. A \(k\)-linear circuit runs on extension coefficients by
applying it to each of the \(h\) components. Diagonal scalings and
Krylov vector operations contribute \(O(h^2(u+v))\) base-field
operations per vector step with elementary extension arithmetic.
A nonzero \(K\)-kernel vector yields a nonzero \(k\)-kernel vector by
taking a nonzero coordinate component in a \(k\)-basis of \(K\).
We regard the representation of \(K\) as fixed for the relevant
dimensions. The resulting dependence on \(h\) is polylogarithmic.

The transposition principle for linear straight-line programs gives
a circuit for \(M^{\mathsf T}\) of size \(O(W)\) from one for \(M\)
\cite{BLS}. One traverses the linear gates backwards, accumulating
adjoint coordinates by the same scalars. The assertion applies
after the input-independent data and any received-word-dependent
scalars have been fixed. In particular, the powers of the received
symbols used by the list interpolation operator can be prepared
before the transposed circuit is applied. The cost of forming those
powers is included in the interpolation budget.

\subsection{Polynomial arithmetic over truncated series rings}

We use quasi-linear univariate polynomial multiplication, remainder
trees for multipoint evaluation, and interpolation by product trees.
Over \(k[t]/t^d\), division by a monic polynomial uses reversal and
series inversion. Interpolation at nodes whose differences are units
uses the same product-tree construction, since all the required
denominators are units. For polynomials of length \(a\) with
coefficients in this ring, packing powers of the polynomial variable
in blocks of length at least \(2d-1\) reduces a product to one
ordinary \(k\)-polynomial product of size \(O(ad)\). These operations
give evaluation and interpolation in \(\softO(ad)\) base-field
operations at \(a\) such nodes. Distinct simple roots modulo \(t\)
lift by Hensel iteration using the inverse of the derivative at each
step. Simultaneous evaluation of an equation and its derivative at
all lifted nodes permits the same quasi-linear bound when the input
equation in the local ring has size \(O(ad)\).

\section{Decoding frameworks}\label{sec:frameworks}

\subsection{Unique decoding}\label{sec:unique}

Suppose an \(n\)-dimensional space \(V\subset R\) contains \(L_v\)
for all \(0\le v<n\). Assume that \(\mathcal E=\ev_D|_V\) is an
isomorphism onto \(k^n\) and that the relevant inclusions \(\iota_v\)
and projections along \(L_v\) are coordinate maps in a fixed
representation of \(V\). Let \(T\ge n\) bound the cost of
\(\mathcal E,\mathcal E^{-1}\) and their transposes, including the
coordinate maps. It is important here that \(\mathcal E^{-1}\) is
defined on the entire received space.

\begin{theorem}[Unique decoding]\label{thm:unique}
Let \(\tau_g=\lfloor(n-m-g-1)/2\rfloor\ge 0\).
Under the stated linear interfaces, a Las Vegas decoder recovers
the standard coordinates of \(f\in L_m\) from any received word
at distance \(e\le\tau_g\) from \(\ev_D(f)\). Its expected cost is
\[
\softO((e+1)T)+T_{\mathrm{frac}},
\]
where \(T_{\mathrm{frac}}\) is the cost of exact quotient recovery.
For bounded extension degree the interpolation term is
\(O((e+1)T)\). Given fixed local expansion and recovery matrices,
one may take \(T_{\mathrm{frac}}=O(n^2)\).
\end{theorem}

\begin{proof}
Set \(A=\tau_g+g\), \(B_{\mathrm u}=A+m\), and write
\(E_{\rm err}\) for the error divisor. The residual is
\[
M_r=\Pi_{>B_{\mathrm u}}\mathcal E^{-1}
           \operatorname{diag}(r)\mathcal E\iota_A,
\]
where \(\Pi_{>B_{\mathrm u}}\) has kernel \(L_{B_{\mathrm u}}\).
For \(f\in L_m\), multiplication by \(f\) sends \(L_A\) into
\(L_{B_{\mathrm u}}\), so the residual factors through multiplication by
the error vector, of rank at most \(e\). If \(h\in\ker M_r\), then
\(\lambda=\mathcal E^{-1}\operatorname{diag}(r)\mathcal E(h)\)
is in \(L_{B_{\mathrm u}}\) and equals \(hf\) on the \(n-e\)
correct positions. Since \(B_{\mathrm u}+e<n\), it follows that
\(\lambda=hf\) as functions. At each erroneous position this identity
forces \(h\) to vanish. Conversely, any \(h\in L_A\) vanishing on
all errors belongs to the kernel. Thus
\[
\ker M_r=\RR(A\PP-E_{\rm err}),\qquad
\rk M_r\le e.
\]
The kernel is nonzero since \(A-e\ge g\). Apply
Lemma~\ref{lem:kernel}, descend to \(k\), and compute \(\lambda\)
with one inverse evaluation. Divide \(\lambda\) by \(h\) exactly
and check the evaluation distance. The radius is strictly below
half the designed distance, so the recovered message is unique.

For the general quadratic quotient, choose a fixed rational
evaluation point and a parameter \(t\). Compute the expansions of
\(h,\lambda\) through \(t^{A+m}\) using fixed matrices with \(O(n^2)\)
entries. The precision suffices because a nonzero \(h\in L_A\) can
vanish at the point to order at most \(A\). Remove the common
factor \(t^{\ord_t(h)}\) from the two truncated inputs and divide by
the resulting unit to precision \(m+1\). The map from \(L_m\) to that
jet space is injective by the zero bound, so a fixed left inverse
recovers the coordinates of \(f\) in \(O(n^2)\) operations.
The quotient identity is proved above on every promised input.
Evaluation and the distance check cost \(O(T)\).
\end{proof}

\subsection{List decoding}\label{sec:list}

Fix a radius \(\tau\), a multiplicity \(s\ge 1\), a degree
\(\ell\ge s\), and a weighted pole budget \(B\ge 0\). Write
\(U_j=L_{B-jm}\), for \(0\le j\le\ell\), and assume
\begin{equation}\label{eq:GS}
\sum_{j=0}^{\ell}\dim U_j> n\binom{s+1}{2},
\qquad B<s(n-\tau).
\end{equation}
The first inequality gives a nonzero certificate for every received
word. For a message \(f\) at distance at most \(\tau\), a certificate
\(P(Z)=\sum_j P_jZ^j\) has \(P(f)\in L_B\), with at least \(s\)
vanishing orders at each of at least \(n-\tau\) positions.
Therefore \(P(f)=0\).

For each \(0\le b<s\), put \(d_b=s-b\). Assume an explicit linear
splitting
\[
U_b=C_b\oplus H_b,\qquad H_b=\ker(J_{d_b}|_{U_b}).
\]
Assume also a linear map
\(\sigma_b:\mathcal J_{d_b}\longrightarrow C_b\) which inverts
\(J_{d_b}:C_b\to J_{d_b}(U_b)\) on its image. It is defined on
all of \(\mathcal J_{d_b}\). Its values away from the image may be
chosen arbitrarily subject to linearity. The complexity parameter
\(T\ge n\) bounds forward encoding and the cost of applying the
relevant jet maps, sections, kernel embeddings, and their
transposes, up to factors polynomial in \(s,\ell\). The ambient
coordinate windows and their projections and embeddings are
included in this bound. In the applications their size is
polynomial in \(s,\ell\) times \(n\).

\begin{theorem}[Error-sensitive list decoding]\label{thm:list}
Assume the splitting interfaces and \eqref{eq:GS}. For every received
word \(r\), put \(e=\min_{f\in L_m}d_H(r,\ev_D(f))\).
There is a Las Vegas decoder that returns exactly the messages
within distance \(\tau\), in expected time
\[
\softO\bigl(\poly(s,\ell)(e+1)T\bigr)+T_{\mathrm{root}}.
\]
Here \(T_{\mathrm{root}}\) includes recovery of all distinct
message functions from a single nonzero certificate, exact
substitution, and distance filtering. There are at most \(\ell\)
output messages.
\end{theorem}

\begin{proof}
Use \(P_s,\ldots,P_\ell\) and \(u_b\in H_b\) for \(0\le b<s\) as
free variables. For a jet vector \(v\), let \(r^{[j]}\odot v\) denote
componentwise multiplication by \(r_i^j\). With \(b\) descending from
\(s-1\) to \(0\), form
\begin{align*}
v_b(r)&=-\sum_{j>b}\binom{j}{b}\,r^{[j-b]}\odot J_{d_b}(P_j),\\
P_b&=\sigma_b(v_b(r))+u_b,\qquad
w_b(r)=v_b(r)-J_{d_b}(P_b).
\end{align*}
The residual \(M_r\) maps the free variables to \((w_b(r))_{b<s}\).
Its kernel is isomorphic to the space of GS certificates, including
the zero certificate. A zero residual gives all Hasse equations.
For the converse, each GS solution has unique free variables,
obtained from the high coefficients and the differences
\(P_b-\sigma_b(v_b(r))\). Reconstruction is injective into the full
coefficient space even before testing the residual: if all coefficients
vanish, then each \(v_b\) vanishes and all free variables are zero.
The dimension condition guarantees a nonzero kernel vector.

Let \(c=\ev_D(f)\) be a closest codeword. First \(M_c=0\). To see this,
hold the high coefficients fixed and subtract the remainder upon
division of their polynomial by the monic \((Z-f)^s\).
The new polynomial is divisible by \((Z-f)^s\). Both the division
and the remainder respect the weighted pole budget because \(f\in L_m\).
At each \(P_i\), \(Z-f\) belongs to \((t_i,Z-c_i)\).
For \(b=s-1,\ldots,0\), one may add \(a_b(Z-f)^b\) with \(a_b\in H_b\)
to set the kernel component at position \(b\) to its prescribed value.
This changes no higher coefficient. It preserves the pole bounds and
the multiplicity, since \(a_b\) vanishes to order at least \(s-b\) on
all of \(D\). Every set of free variables thus yields a solution at \(c\).

To compare \(r\) and \(c\), regard each formula for \(v_b\) at \(r\)
as the formula at \(c\) on the current higher coefficients plus an
injection
\[
\eta_b=-\sum_{j>b}\binom jb
  \bigl(r^{[j-b]}-c^{[j-b]}\bigr)\odot J_{d_b}(P_j).
\]
This injection has support only at the \(e\) differing positions.
The triangular computation at \(c\), with formal injection variables,
is linear. Its residual from the original free variables is zero,
so \(M_r\) factors through \((\eta_b)_{b<s}\), a space of dimension
at most \(e\sum_{b<s}d_b=e\binom{s+1}{2}\).

One forward application uses \(O(s(\ell+1))\) jet operations
and at most \(O(ns^2(\ell+1))\) scalar operations to assemble the
jet combinations. The transpose has the same cost.
Lemma~\ref{lem:kernel}
therefore gives the claimed interpolation cost, including recovery
of the certificate and a check of its original Hasse equations.
The equation system is \(k\)-linear, so a nonzero base-field component
of an extension-field kernel vector suffices. Finally
\eqref{eq:GS} ensures that every required message is among the
function roots. Exact substitution and distance testing give precisely
the desired list. The degree of a nonzero certificate bounds the
number of distinct roots over the function field.
\end{proof}

\section{Application to \texorpdfstring{\(C_{ab}\)}{Cab} codes}\label{sec:cab}

Let \(X\) have a smooth affine \(C_{ab}\) model \(H(x,y)=0\), where
\(\gcd(a,b)=1\), \(H\) is monic of degree \(a\) in \(Y\), and \(X^b\)
has a nonzero coefficient. The other terms have weight at most \(ab\)
for weights \(a,b\). The smooth model has a unique rational point
\(\PP\) at infinity. Its functions regular away from \(\PP\) have
normal forms in \(\bigoplus_{j=0}^{a-1}k[x]y^j\),
with \(\pole(x)=a\), \(\pole(y)=b\), and
\(g=(a-1)(b-1)/2\) \cite{BRScab}. The pole orders of the normal-form
monomials \(x^iy^j\) are distinct, and those of weight at most \(v\)
give the standard basis of \(L_v\).
Choose \(N_x\) distinct abscissas \(\alpha\in k\) with \(a\)
distinct \(k\)-roots of \(H(\alpha,Y)\) each. The evaluation set
consists of all these \(n=aN_x\) points. The equation and the fibre
coordinates are given. We assume \(g=O(n)\).
For \(a=1\), use the ordinary polynomial representation \(R=k[x]\)
and the abscissas. The same arguments then use univariate Hermite
evaluation and interpolation, with \(\mu=1\) and \(\delta=1\)
in the local root method below. In the following size estimates
for \(H\) we take \(a\ge2\), so \(ab=O(g+a)\).

\subsection{Unique decoding}\label{sec:cab-u}

The space
\[
V=\left\langle x^iy^j:0\le i<N_x,\ 0\le j<a\right\rangle_k
\]
contains \(L_v\) for \(v<n\). To evaluate it, evaluate each
\(x\)-polynomial at the \(N_x\) abscissas, then evaluate the
degree-\(<a\) polynomial in \(y\) on each fibre. Both steps are
invertible, and product-tree algorithms give cost \(\softO(n)\) in
both directions. Transposition gives the same bound for the adjoints.
Theorem~\ref{thm:unique} now gives the unique interpolation bound.

\paragraph{Multiplication in the function ring.}
Choose one of the split fibres, at \(x=\alpha\), and let
\(t=x-\alpha\). Its distinct roots lift to
\(\beta_j(t)\in k[t]/t^d\), since \(H_Y(\alpha,\beta_j(0))\ne0\).
The Chinese remainder isomorphism is
\begin{equation}\label{eq:cab-fibre}
R/(t^d)\ \longrightarrow\ 
\prod_{j=1}^{a} k[t]/t^d,\qquad
F\ \longmapsto\ \bigl(F(\alpha+t,\beta_j(t))\bigr)_j.
\end{equation}
Interpolation in \(Y\) over \(k[t]/t^d\) gives its inverse followed
by the reverse shift from \(t\) to \(x\). The equation coefficients
can be shifted to the fibre using fast remainders and Taylor shifts,
at cost \(\softO(ab+ad)\), since \(H\) has \(O(ab)\) coefficients.
Simultaneous Hensel lifting uses batch evaluation of \(H\) and
\(H_Y\) at the current nodes and costs \(\softO(ad)\) beyond that
shift. For \(F\in L_{b_1}\) and \(G\in L_{b_2}\), take
\(ad>b_1+b_2\). The true product has \(x\)-degree \(<d\) in each
normal-form coefficient. Thus applying \eqref{eq:cab-fibre},
multiplying in the truncated series rings, and interpolating
recovers \(FG\) in \(R\). The cost is
\(\softO(b_1+b_2+ab+a)=\softO(b_1+b_2+g+a)\).

\begin{proposition}[Exact quotient in a split-fibre representation]
\label{prop:quotient}
Suppose \(R=\bigoplus_{i=0}^{\mu-1}k[x]Y_i\), \(Y_0=1\),
\(\pole(x)=\mu\), and \(w_i=\pole(Y_i)\) are distinct modulo \(\mu\).
Assume \(W_0=\max_i w_i=O(g+\mu)\) and true products of pole
budget \(L\) cost \(\softO(L+g+\mu+1)\).
Given \(0\ne h\in L_A\) and \(\lambda=hf\) with \(f\in L_m\),
one recovers \(f\) deterministically in its normal-form coordinates
in \(\softO(A+m+g+\mu+1)\) operations.
\end{proposition}

\begin{proof}
Write \(u=1/x\), \(s_i=\lceil w_i/\mu\rceil\), and
\(Z_i=u^{s_i}Y_i\). The values \(\rho_i=\ord_{\PP}(Z_i)=\mu s_i-w_i\)
are a permutation of \(0,\ldots,\mu-1\).
Every monomial \(u^jZ_i\) has valuation \(\mu j+\rho_i\), with
no equal values for distinct monomials. Consequently the completion
of the local ring at \(\PP\) is
\[
\widehat{\mathcal O}_{\PP}=\bigoplus_i k[[u]]Z_i.
\]
Indeed, the valuation on finite Laurent sums is their minimum
monomial valuation, and completion is coordinatewise in the \(u\)-adic
topology. In the quotient modulo the \(N\)-th power of the maximal
ideal, keep only the terms with \(\mu j+\rho_i<N\). Multiplication
in this quotient uses two shifts by a power of \(x\) to turn the
input arrays into elements of \(R\), a true product there, followed
by the inverse shift and truncation. Using
\(x^{\lceil N/\mu\rceil-1+\max s_i}\) clears the denominators in
each input. The corresponding pole window is \(O(N+W_0+\mu)\).

Let \(b=\lceil m/\mu\rceil\), \(N=\mu b+1\), and \(a_0=\pole(h)\).
Choose \(j\) with \(w_j\equiv-a_0\bmod\mu\), put
\(\kappa=(a_0+w_j)/\mu\), and compute
\[
U=hY_j u^\kappa,\qquad C=\lambda Y_j u^{\kappa+b}.
\]
Then \(U\) is a local unit and \(C=U(u^bf)\). In the finite quotient
at precision \(N\), let \(c\in k^\times\) be the residue of \(U\)
and start with \(q=C/c\), \(z=1-U/c\). Replace
\((q,z)\) by \((q(1+z),z^2)\). The identity \(Uq=C(1-z)\)
is preserved, and \(z\) becomes zero after \(O(\log(N+1))\) rounds.
Reading the coordinate of \(u^{b-s_i-j}Z_i\) gives the coefficient
of \(x^jY_i\) whenever \(\mu j+w_i\le m\), because its valuation is
at most \(\mu b<N\). A final true multiplication checks \(hf=\lambda\).
The pole windows in normalization and verification are
\(O(A+m+g+\mu+1)\).
\end{proof}

Apply Proposition~\ref{prop:quotient} with \(\mu=a\), \(Y_i=y^i\),
and \(W_0=2g+a-1\). The resulting unique decoder returns the
standard message within radius \(\tau_g\), with expected
\(\softO((e+1)n)\) interpolation and deterministic \(\softO(n)\)
exact quotient recovery.

\subsection{List decoding}\label{sec:cab-l}

\paragraph{Fast jet splitting.}
Put \(\Gamma=\prod_\alpha(x-\alpha)\). Each fibre is unramified
and accounts for the complete zero divisor of its \(x-\alpha\),
so \((\Gamma)=D-n\PP\). In the normal form, divide each
\(x\)-coefficient by \(\Gamma^d\). For any \(v\) this gives
\begin{equation}\label{eq:split-kernel}
L_v=C_{v,d}\oplus\Gamma^d L_{v-dn},\qquad
C_{v,d}=\left\{\sum_i f_i(x)Y_i\in L_v:\deg f_i<dN_x\right\},
\end{equation}
where \(\mu=a\) and \(Y_i=y^i\) in this section. Indeed the
degree bound in each channel is \(\deg f_i\le\lfloor(v-w_i)/\mu\rfloor\).
Monic division preserves that bound on the remainder and
lowers it by \(dN_x\) on the quotient.
The summand \(\Gamma^d L_{v-dn}\) is exactly \(\ker(J_d|_{L_v})\).

To extend the section to arbitrary jet vectors, apply the inverse
fibre maps \eqref{eq:cab-fibre} at every abscissa, followed by
Hermite interpolation in \(x\) of each channel modulo \(\Gamma^d\).
Finally discard monomials of pole order \(>v\). On actual jets
of \(L_v\), the channel remainders already satisfy the pole cap,
so this is the required section. The kernel embedding multiplies
each channel by \(\Gamma^d\). Forward transforms use Hermite
evaluation and the forward fibre maps.
All defining coefficient polynomials of \(H\) can be evaluated at the
fibres to precision \(d\) by the same Hermite trees, for total
\(\softO(ab+nd)\) cost. The fibre lifts, all local transforms, and
their inverses use \(\softO(nd)\) more operations. Including the
input and output windows, each linear map costs
\(\softO(\max(v,0)+nd+g+a)\). These are linear circuits after the
fibre data are fixed, so their transposes have the same complexity.
With \(v\le B<sn\), Theorem~\ref{thm:list} gives the desired
\(\softO(\poly(s,\ell)(e+1)n)\) interpolation term.

\paragraph{All roots in the normal-form representation.}
We give the root argument here in a form also used in
Section~\ref{sec:gfft-l}. In addition to the hypotheses of
Proposition~\ref{prop:quotient}, assume that a known complete
unramified fibre at \(x=\alpha\) has fast forward and inverse jet
maps to arbitrary precision \(d\), of cost \(\softO(\mu d+g+\mu+1)\)
in a normal-form window of size \(O(\mu d+g+\mu+1)\).
Assume \(k(X)/k(x)\) is separable and that a known nonzero
\(\delta\in R\) of pole order \(O(g+\mu)\) satisfies
\(\mathcal U(R)\subseteq R\) for \(\mathcal U=\delta\,d/dx\).
For \(C_{ab}\) we take \(\delta=H_Y(x,y)\).
It is nonzero on a split fibre. The identities
\(\mathcal U(x)=H_Y\) and \(\mathcal U(y)=-H_X\) prove integrality.
The weighted degree bound gives
\(\pole(H_Y)\le ab-b=2g+a-1\).

\begin{lemma}[Factor lifting and precision along a root branch]
\label{lem:root-precision}
Let \(S=\widehat{\mathcal O}_{\PP}\), let \(\m\) be its maximal
ideal, and write \(F_\infty=\operatorname{Frac}(S)\).

\smallskip
\noindent
\emph{(i)} If a polynomial \(G\in S[Z]\) of degree at most \(L\)
has reduction \(A_0 B_0\) with \(A_0\) monic of degree \(r\) and
\(\gcd(A_0,B_0)=1\), then there is a unique exact factorization
\(G=AB\) lifting that pair with \(A\) monic of degree \(r\) and
\(\deg B\le L-r\). The factors modulo \(\m^N\) can be computed
from \(G\bmod\m^N\) by precision doubling.

\smallskip
\noindent
\emph{(ii)} Fix a target precision \(t_0\ge1\) and a degree bound
\(\ell\). At a recursion node of target precision \(t\le t_0\),
suppose the data are the reduction of an exact monic
\(F\in S[Z]\) of degree \(d\le\ell\), at coefficient precision
\(N\ge t_0+\ell t+\mu\). Let \(\xi_j\) be a chosen element
of valuation \(j\) for each needed integer \(j\).
For \(0\le j<t\), normalize \(F(\xi_j Z)\) by dividing by
\(\xi_\nu\), where \(\nu=\min_i(v(F_i)+ij)\).
If \(c\in k^\times\) is a root of multiplicity \(r\) of the
normalized reduction, the branch \(Z=\xi_j(c+Y)\) has an
exact monic factor of degree \(r\) whose roots in \(F_\infty\)
correspond exactly to the roots of \(F\) in that residue class.
Its truncation is computable at precision
\(N-\nu\ge t_0+\ell(t-j)+\mu\).
An exact integral translation of the variable preserves the
precision \(N\).
\end{lemma}

\begin{proof}
For (i), begin with lifts of \(A_0,B_0\) of the indicated
degrees. Given a current pair \(A,B\), let \(E=G-AB\) and let
\(C=B^{-1}\bmod A\). This inverse exists over the complete
coefficient ring because it exists modulo \(\m\), and it
can be computed by Newton iteration in the quotient by the
monic \(A\). Set
\[
\Delta A=EC\bmod A,\qquad
\Delta B=(E-B\Delta A)\mathbin{\mathrm{quo}} A.
\]
The division is exact. The changes preserve the degree bounds
and \(G-(A+\Delta A)(B+\Delta B)=-\Delta A\Delta B\).
If \(E\) vanishes modulo \(\m^u\), both changes vanish modulo
\(\m^u\) and the new error vanishes modulo \(\m^{2u}\).
The coefficientwise limit is an exact pair by completeness.
For uniqueness at any precision, compare two pairs agreeing
modulo \(\m^u\), divide their differences by a uniformizer to
the power \(u\), and reduce the product identity. The resulting
differences \(a,b\) satisfy \(aB_0+A_0b=0\).
Reduction modulo \(A_0\) gives \(a=0\) because \(\deg a<r\)
and \(B_0\) is invertible there. Then \(b=0\).
Induction proves uniqueness at every precision. This also proves
that a lift computed from truncated input is the truncation of
the exact pair. The number of lifting steps is \(O(\log(2+N))\),
and each step uses polynomially many coefficient operations
in \(L,\log(2+N)\).

For (ii), the monic term gives \(\nu\le dj\).
Since \(N>dt\), an unknown coefficient of valuation at least
\(N\) cannot affect the minimum or the normalized reduction.
The translated normalized polynomial
\[
\xi_\nu^{-1}F\bigl(\xi_j(c+Y)\bigr)
\]
has reduction \(Y^r B_0(Y)\) with \(B_0(0)\ne0\).
Part (i) gives its exact monic factor \(A\) lifting \(Y^r\).
Every integral root of \(A\) reduces to zero, and the exact
cofactor evaluates to a unit for \(Y\in\m\).
Thus the roots of \(A\) give precisely the desired branch.
Scaling by \(\xi_j\) in the variable is integral, and division
by \(\xi_\nu\) loses at most \(\nu\) coefficient orders. Hence
\[
N-\nu\ge t_0+\ell t+\mu-dj\ge t_0+\ell(t-j)+\mu .
\]
Substitution by an exactly chosen integral translation preserves
congruence modulo \(\m^N\).
\end{proof}

\begin{proposition}[Complete function roots]\label{prop:allroots}
Under these hypotheses, let \(P(Z)=\sum_j P_j Z^j\in R[Z]\)
be nonzero of degree at most \(\ell\), with
\(\pole(P_j)+jm\le B\) for every nonzero coefficient.
All distinct roots in \(L_m\) can be computed by a Las Vegas
algorithm in an expected number of base-field operations bounded by
\[
H_*\poly\bigl(\ell,\log(2+H_*),\log |k|\bigr),
\qquad H_*=B+(\ell+1)(m+\mu+1)+g+1 .
\]
The algorithm includes exact substitution and permits nonmonic
certificates and inseparable or multiple roots.
\end{proposition}

\begin{proof}
Let \(S=\widehat{\mathcal O}_{\PP}\), with maximal ideal \(\m\),
normalized valuation \(v\), and fraction field \(F_\infty\).
Use the coefficient representation \(S=\bigoplus_i k[[u]]Z_i\)
from Proposition~\ref{prop:quotient}. A uniformizer \(\pi\)
is the \(Z_i\) of valuation one, or \(u\) if \(\mu=1\).
For any integer \(j\), a monomial of valuation \(j\) can be written
as \(u^k Z_i\), with \(\mu k+\rho_i=j\).
These monomials provide bounded-height scalings for normalization.
Unit inverses are computed by Newton iteration.
Finite precision elements can be lifted to rational functions with
numerator and denominator pole budgets \(O(N+g+\mu)\) at
precision \(N\), using the shifts in Proposition~\ref{prop:quotient}.
More generally, division by a nonzero denominator in such a
rational representation uses the valuation monomial and a unit
inverse after removing its valuation. All these operations have
soft-linear cost in the pole and precision window.

\medskip
\noindent\emph{Frobenius and Cartier operations.}
If \(a\in R\) is a \(p\)-th power in the function field, its
\(p\)-th root is in \(R\) and has pole order at most
\(\lfloor\pole(a)/p\rfloor\). Take \(\mu d>\lfloor\pole(a)/p\rfloor\)
and compute \(pd\)-jets on the fixed fibre. Retain terms with
exponent divisible by \(p\) and apply inverse Frobenius to the
scalar coefficients. The inverse \(d\)-jet map reconstructs
the root, which is checked by taking its \(p\)-th power.
For a rational function \(A/C\), the same method applied to
\(AC^{p-1}\) gives the numerator of a \(p\)-th root with denominator
\(C\). The cost is quasi-linear in the working pole window up
to polynomial factors in \(p,\log |k|\).
To evaluate \(\mathcal U(a)\) for \(a\in R\), differentiate at all
branches of the fixed fibre with respect to \(x-\alpha\),
multiply the jets by \(\delta\), and transform back.
Since \(dx\) is regular at finite points and has divisor degree
\(2g-2\), the safe pole bound
\(\pole(\mathcal U(a))\le\pole(a)+\pole(\delta)+2g+1\) suffices
when the derivative is nonzero.

For a Laurent series in \(\pi\), write \(\mathcal C_{0,p}\) for
the additive operator retaining exponents divisible by \(p\),
dividing those exponents by \(p\), and taking scalar \(p\)-th
roots. This operator can be evaluated on the rational lifts
without expanding in \(\pi\). The valuation of \(\pi\) implies that
it is a separating element, so \(k(X)=\bigoplus_{i=0}^{p-1}
\pi^i k(X)^p\). With \(\partial=d/d\pi\),
\begin{equation}\label{eq:cartier}
\mathcal C_{0,p}(a)=
   \bigl[-\partial^{p-1}(\pi^{p-1}a)\bigr]^{1/p}.
\end{equation}
Indeed \(\partial\) annihilates the \(p\)-th powers, and applying
the displayed derivative to each summand after multiplying by
\(\pi^{p-1}\) retains only the \(i=0\) summand, with factor \(-1\).
Iteration gives \(\mathcal C_{0,q}\) for \(q\) a power of \(p\),
including the identity for \(q=1\). It satisfies
\[
\mathcal C_{0,q}(a^q)=a,\qquad
v(\mathcal C_{0,q}(a)-\mathcal C_{0,q}(b))
 \ge \left\lceil v(a-b)/q\right\rceil .
\]
Thus input precision \(qt\) suffices for output precision \(t\),
independently of the choice of rational lift.

To bound the arithmetic in \eqref{eq:cartier}, write
\(\pi=A_0/C_0\) and \(V=\mathcal U(A_0)C_0-A_0\mathcal U(C_0)\).
Then \(\partial=(C_0^2/V)\mathcal U\) and \(V\ne 0\).
For fixed \(H,V\) and a current denominator \(H^aV^b\),
\[
\partial\!\left(\frac{N_0}{H^aV^b}\right)=
\frac{C_0^2\bigl(HV\mathcal U(N_0)-aN_0V\mathcal U(H)
                        -bN_0H\mathcal U(V)\bigr)}
     {H^{a+1}V^{b+2}} .
\]
Absorb \(\pi^{p-1}\) into the initial numerator and denominator
before taking derivatives. The increments of the denominator
exponents and of the numerator pole order are then bounded
linearly in the number of derivatives. In detail, if \(h\) is the
input numerator and denominator pole bound and \(H_0=g+\mu+1\),
the initial denominator and numerator have poles \(O(h+pH_0)\).
The displayed recurrence puts the final poles at
\(O(ph+p^2H_0)\). Extraction of the rational \(p\)-th root has
an intermediate window at most \(p\) times this size and output
height again \(O(ph+p^2H_0)\).
After \(\log_p q\) iterations the heights are polynomial in
\(q\) times \(h+H_0\). In the algorithm below \(q\le\ell\).

\medskip
\noindent\emph{Covering local roots.}
Consider a monic polynomial \(F\) of degree \(d\ge1\) over \(S\).
The task is to cover its roots in \(F_\infty\) modulo \(\m^t\).
The algorithm stores the polynomial and the affine changes of
variable along the current path. It uses coefficient precision
greater than \(dt\). Integral roots of valuation at least
\(t\), including zero, are covered by the zero ball. To determine
whether to record that ball, scale at valuation \(t\) and divide by
the minimum coefficient valuation of the scaled polynomial.
The degree of its reduction counts the geometric roots of
valuation at least \(t\), with multiplicity. For roots
of valuation \(j<t\), the lower Newton polygon gives the possible
integer \(j\ge0\). Rescale the variable by a monomial of
valuation \(j\) and divide the coefficients by a monomial of
valuation \(\nu=\min_i(v(F_i)+ij)\). The rescaled reduction has
one nonzero residue \(c\in k^\times\) for each possible initial
coefficient of a base-field root at that valuation. For each
such \(c\) of multiplicity \(r<d\), apply the branch step of
Lemma~\ref{lem:root-precision}. The local target becomes \(t-j\).
Each group accounts
for \(r\) geometric roots with multiplicity, and the sum across
groups, including the high-valuation group, is at most \(d\).

The sole case without a degree drop occurs when one residue group
has multiplicity \(d\). Then all \(d\) geometric roots have the
same \(j<t\) and the same initial coefficient. Keep the
original variable. Write \(q=p^{v_p(d)}\)
and \(m_0=(d/q)\bmod p\in k^\times\), and use the new centre
increment
\[
\Delta=-\mathcal C_{0,q}(F_{d-q}/m_0)\bmod \m^t .
\]
Choose a rational lift of this increment and translate the
original variable by that exact element at full working precision.

For termination consider such a cluster containing an actual
\(F_\infty\)-root \(\alpha\). Let \(\lambda\) be the minimum
valuation of a difference of two distinct geometric roots, with
\(\lambda=\infty\) if they coincide. In the whole-cluster case
\(\lambda>j\). Writing the other roots as \(\alpha+\epsilon_i\),
Lucas's binomial formula and the elementary symmetric formula
for \(F_{d-q}\) give
\[
F_{d-q}=-m_0\alpha^q+E,\qquad v(E)\ge(q-1)j+\lambda.
\]
Indeed each error term contains at least one \(\epsilon_i\),
and all \(\epsilon_i\) have valuation at least \(\lambda\).
The coefficient identity lies in \(F_\infty\), where the
Cartier map applies. Hence
\[
v(\alpha-\Delta)
 \ge \min\!\left(t,\left\lceil\frac{(q-1)j+\lambda}{q}\right\rceil\right).
\]
Translation preserves \(\lambda\). If the whole-cluster case
persists, its common valuation must increase toward
\(\min(t,\lambda)\), with the remaining gap reduced by a factor
at most \(1-1/q\) before rounding. Once the gap is less than
one, rounding reaches the integer precision threshold or ends the
whole-cluster case, since common first terms at valuation
\(\lambda\) would give all differences valuation \(>\lambda\).
For \(\lambda=\infty\), one step suffices. Thus after
\(O(d\log(2+td))\) such steps a group containing a base-field
root must split, enter the high ball, or terminate.
A bound of \(4d(\lceil\log_2((t+1)d^2)\rceil+2)\) steps per node
suffices. If that bound is reached with no progress to a
degree drop or a high ball, the group has no base-field root
and may be discarded. This termination argument uses the
Cartier map only on the base completion, even when other
geometric roots lie in extensions.

Every recursive child has degree strictly smaller than that of
its parent, and child degrees and recorded balls consume at
most the parent's degree. The entire tree has \(O(\ell)\) nodes
and yields at most \(\ell\) centres, after translating and
rescaling back. The centres are candidate prefixes for the
final global check.

\medskip
\noindent\emph{Precision and recovery of the global roots.}
Put \(b=\lceil m/\mu\rceil\), \(D_0=\mu b\), \(t_0=D_0+1\), and
\(c_0=\lceil(B+\ell(D_0-m))/\mu\rceil\). The polynomial
\[
u^{c_0}P(u^{-b}Z)
\]
is integral, and every \(f\in L_m\) that is a root of \(P\)
gives an integral root \(u^bf\) of this polynomial.
Start at precision
\(\mu c_0+(\ell+1)t_0+\mu\), which is \(O(H_*)\).
Removing the common coefficient valuation loses at most
\(\mu c_0\), since each nonzero \(P_j\in R\) has nonnegative pole
order. A nonzero constant reduction gives no integral roots.
Otherwise factor the reduction into its monic associate and its
leading scalar. Lemma~\ref{lem:root-precision}(i) gives a monic
factor at the starting precision, and the complementary factor
evaluates to a unit on \(S\). The integral roots are exactly
those of the monic factor.

The invariant is that each node stores the truncation of its
exact monic polynomial at precision \(N\ge t_0+\ell t+\mu\).
An exact affine map \(Z=C+MY\) back to the original local
variable has \(v(M)=t_0-t\). The algorithm can store the
successive translations and scales and compose them at the
required precision during recovery. At the initial node \(C=0\) and
\(M=1\). A branch \(Y=\xi_j(c+Y')\) changes \(M\) to
\(M\xi_j\) and \(t\) to \(t-j\). Lemma~\ref{lem:root-precision}(ii)
maintains the coefficient bound and transports every actual root
in that class to the exact child. An integral translation by the
chosen Cartier increment changes only \(C\) in the affine map and
preserves the coefficient bound. Since \(q\le d\le\ell\), the
bound covers the \(qt\) input precision of Cartier as well as the
valuation decisions through \(t\).

Starting with any true integral root, a node either covers it
by the high-valuation ball, sends it to a child, or continues
with the translated root of its exact polynomial. The termination
bound for an exact polynomial containing a base-field root
therefore applies to every such path. Once covered modulo
\(\m^t\), the root is covered modulo \(\m^{t_0}\) in the original
variable because \(v(M)+t=t_0\). This proves completeness of the
prefix coverage before the global check.

For each centre read the \(L_m\) coefficients from its
\(u^jZ_i\)-coordinates modulo \(\m^{t_0}\), as in
Proposition~\ref{prop:quotient}. A centre covering \(u^bf\)
gives exactly the coefficients of \(f\). Check \(P(f)=0\)
by true function multiplication, then remove duplicates.
This recovers every global message root and certifies every
returned candidate.

Computing all residue roots of \(G\in k[Z]\) uses
\(\gcd(G,Z^{|k|}-Z)\) and randomized splitting of its distinct
linear factors. After reduction modulo \(G\), the exponentiation
is polynomial in \(\deg G,\log |k|\). For the splitting, use a
random polynomial and a quadratic character in odd
characteristic, or the trace to \(\mathbb F_2\) in characteristic
two. At distinct roots the random values are independent, and
a nontrivial split has constant success probability. The
product of the recovered factors certifies completeness, and
multiplicities in \(G\) are determined by division.
This is the only random step in the root computation.
There are polynomially many local operations in
\(\ell,\log(2+H_*)\), each on a window of size
\(H_*\poly(\ell)\) by the height and precision estimates.
This proves the cost bound.
\end{proof}

\begin{corollary}[Decoding maximal semi-grid \(C_{ab}\) codes]
\label{cor:cab}
Let a smooth \(C_{ab}\) equation and the complete split fibres
specified in Section~\ref{sec:cab} be given. Assume \(g=O(n)\) and
\(0\le m<n\).
\begin{enumerate}
\item If \(\tau_g=\lfloor(n-m-g-1)/2\rfloor\ge0\), then for a
received word with \(e\le\tau_g\) errors, unique decoding to
the standard \(x^iy^j\) message coordinates costs
\(\softO((e+1)n)\) in expectation. The exact quotient
contributes a deterministic \(\softO(n)\).
\item If \(\log|k|\) is polylogarithmic in \(n\) and
\((s,\ell,B,\tau)\) satisfies \eqref{eq:GS}, then list decoding
returns all messages within \(\tau\) in the same coordinates.
Writing \(e\) for the distance to the code, the expected
interpolation cost is \(\softO(\poly(s,\ell)(e+1)n)\) and the
expected all-root and distance-filtering cost is
\(\softO(\poly(s,\ell)n)\).
\end{enumerate}
\end{corollary}

\begin{proof}
For unique decoding, the full evaluation isomorphism and
Proposition~\ref{prop:quotient} give the two bounds in
Theorem~\ref{thm:unique}. For list decoding, the jet splitting
in \eqref{eq:split-kernel} gives Theorem~\ref{thm:list}.
Since \(B<sn\), \(m<n\), \(\mu=a\le n\), and \(g=O(n)\),
Proposition~\ref{prop:allroots} gives the stated backend bound.
At most \(\ell\) evaluations are needed for distance filtering.
\end{proof}

\begin{remark}
The construction applies to non-Galois covers. For example,
\(y^3+y=x^4+1\) over \(\mathbb F_{37}\) has genus \(3\) and
16 complete split \(x\)-fibres, giving \(n=48\) when all are used.
The cubic discriminant \(-4-27(x^4+1)^2\) is nonconstant and
square-free over \(\mathbb F_{37}\), so it has a simple zero over
the algebraic closure. The cubic is irreducible by its coprime
pole weights. Its discriminant therefore certifies that the cover
is non-Galois.
\end{remark}

\Needspace{8\baselineskip}
\section{Application to GFFT towers}\label{sec:gfft}

Let
\[
k(x)=F_0\subset F_1\subset\cdots\subset F_h=k(X),\qquad
F_i=F_{i-1}(y_i),\quad a_i=[F_i:F_{i-1}]\ge2 .
\]
Set \(\mu_i=\prod_{j=1}^i a_j\), with \(\mu_0=1\) and \(\mu=\mu_h\).
At every step assume the P4 hypotheses of Li et al.\ \cite{GFFT}.
Each extension is abelian and acts on its generator by \(k\)-affine
transformations. The rational place above infinity is totally ramified
in the step. The pole order \(d_i\) of \(y_i\) there is coprime to \(a_i\),
and \(1,y_i,\ldots,y_i^{a_i-1}\) is an integral basis at every other
place of \(F_{i-1}\). We use an effective model with explicit defining
relations in power coordinates and given split-fibre coordinates.
For the adapted GFFT basis, the smooth subgroup chains and their norm
polynomials from \cite{GFFT} are also given. The quasi-linear bounds
below use product trees and can operate directly in power coordinates.

The evaluation divisor consists of the complete fibres of
\(N_x\) distinct finite rational places \(x=\alpha\) that split
completely through every level, so \(n=\mu N_x\).
We assume \(g=O(n)\).
Iteration of the integral bases gives the normal form
\[
R=\bigoplus_{\boldsymbol j}k[x]Y_{\boldsymbol j},\qquad
Y_{\boldsymbol j}=\prod_{i=1}^h y_i^{j_i},\quad 0\le j_i<a_i .
\]
The weights \(w_{\boldsymbol j}=\sum_i(\mu/\mu_i)j_i d_i\) are
distinct modulo \(\mu\). Reduce a weight difference modulo \(a_h\)
to fix \(j_h\) by coprimality and repeat at each lower level.
The largest weight \(W_0\) is \(2g+\mu-1\).
Indeed, counting the monomials of weight at most \(v\) for all
sufficiently large \(v\) gives
\(g=\mu^{-1}\sum_{\boldsymbol j}w_{\boldsymbol j}-(\mu-1)/2\)
by Riemann--Roch. Complementing each \(j_i\) to \(a_i-1\) shows
that the average weight is \(W_0/2\).

\subsection{Unique decoding}\label{sec:gfft-u}

At precision one, use the full box
\[
V=\left\langle x^jY_{\boldsymbol i}:0\le j<N_x,\ 
               0\le i_l<a_l\ (1\le l\le h)\right\rangle_k .
\]
It contains \(L_v\) for \(v<n\). Evaluate the base coefficients
at the abscissas and then evaluate through the split fibre tree.
Each step is univariate evaluation at distinct nodes and can be
inverted by interpolation. Both directions and their transposes
cost \(\softO(n)\) by the layer accounting below. One may use
ordinary GFFT butterflies where the smoothness and bottom
evaluation assumptions of \cite{GFFT} apply.
Theorem~\ref{thm:unique} gives the expected interpolation
cost \(\softO((e+1)n)\) in radius \(\tau_g\).

\paragraph{Recursive jets and true multiplication.}
For a split abscissa \(\alpha\), write \(t=x-\alpha\) and
\(B_d=k[t]/t^d\). Let \(R_i\) be the functions in \(F_i\)
regular away from the place at infinity. At each level form
\[
\Phi_{i,d}:R_i/(t^d)\longrightarrow B_d^{\mu_i}.
\]
At the bottom this is a univariate shift. At level \(i\), apply
\(\Phi_{i-1,d}\) to each of the \(a_i\) coefficient functions
in the power basis. Then evaluate the polynomial in \(y_i\)
at the \(a_i\) lifted children over each parent branch.
Interpolation at those children reconstructs the coefficient jets.
Distinct roots at precision one give unit node differences
at every precision, so the inverse steps are valid over \(B_d\).

To account for the relation input, a finite abelian subgroup
of the affine group is either a translation group or is conjugate
by a constant translation to a group of scalings. If a nontrivial
scaling occurs, commutation forces every element to fix its unique
fixed point. A translation orbit gives a monic separable additive
polynomial over \(k\), minus its value at \(y_i\). In the scaling
case the monic polynomial has the form \(Y^{a_i}\) minus the
corresponding power of the translated generator. Thus in either
case the relation has the form \(A_i(y_i)=z_i\), after a constant
translation if needed, with \(A_i\in k[Y]\) and \(z_i\in R_{i-1}\)
of pole order \(d_i\) in \(F_{i-1}\). The shift preserves the
integral bases and the weights.
Since \(\sum_i d_i\le W_0\), the total size of the right-hand
sides is \(O(g+\mu)\) in power coordinates. To construct the fibre
data, first evaluate the channel remainders of \(z_i\) at the
base abscissa with precision \(d\), then apply the already
constructed lower-level transforms. Lift the children over each
parent using \(A_i(Y)-z_i\). This preparation uses only the transforms
from the preceding levels.

The top-level transform uses \(\mu/a_i\) instances of length-\(a_i\)
evaluation or interpolation with precision \(d\) at level \(i\).
The cost is \(\softO(\mu d)\) per level. Fibre preparation at
level \(i\) costs \(\softO(d_i+\mu_i d)\), by the arithmetic
in Section~\ref{sec:background}. Summing over at most
\(\log_2\mu\) levels gives \(\softO(\mu d+g+\mu)\) for the
forward and reverse maps on one fibre, including preparation.
For a product of pole budget \(L\), use \(\mu d>L\). Every
normal-form coefficient of the true product has \(x\)-degree
\(<d\), so multiplication on the branches and interpolation
give the true product in \(\softO(L+g+\mu)\).
Proposition~\ref{prop:quotient} now gives deterministic
\(\softO(n)\) exact quotient recovery.

The usual GFFT basis can also be used for the output. At each
level, a fixed monic subgroup norm polynomial of degree \(b\)
divides the univariate representation into coefficient blocks
of degree \(<b\). Balanced division by powers of the monic
polynomial and the reverse balanced multiplication are
soft-linear in the channel width per subgroup level. Recursing
on the blocks gives the conversion between power coordinates
and GFFT coordinates. Distinct leading degrees make the
conversion triangular in pole order. A rectangular power
window of size \(O(L+\mu)\) suffices for pole budget \(L\), so
including all layers costs \(\softO(L+g+\mu)\).

\subsection{List decoding}\label{sec:gfft-l}

Use the parameter \(x-\alpha\) at each point over \(\alpha\).
Apply Hermite evaluation in \(x\) on the power channels,
followed by \(\Phi_{h,d}\) at all fibres, to obtain \(J_d\).
The inverse fibre maps followed by Hermite interpolation recover
the canonical representative modulo \(\Gamma^d\), where
\(\Gamma=\prod_\alpha(x-\alpha)\). As \((\Gamma)=D-n\PP\),
the splitting \eqref{eq:split-kernel} holds in the tower power
coordinates. The inverse followed by the pole cap gives the
section of \(J_d|_{L_v}\), and channelwise multiplication by
\(\Gamma^d\) gives the kernel embedding.

For the relation setup across all fibres, apply Hermite trees
in \(x\) to the relation channels before the lower transforms
and Hensel lifts. Beyond reading and evaluating the relation
coefficients, preparing the children at level \(i\) costs
\(\softO(N_x\mu_i d)\). Each level of the top-level transform
uses total length \(nd\). This gives
\(\softO(\max(v,0)+nd+g+\mu)\) for a jet map or section,
and the analogous bound for the kernel embedding.
The transposes preserve these bounds. Theorem~\ref{thm:list}
therefore yields expected
\(\softO(\poly(s,\ell)(e+1)n)\) interpolation.

For the root algorithm, take \(\delta=\prod_{i=1}^h A_i'(y_i)\).
It is nonzero, with \(\pole(\delta)\le W_0\).
Implicit differentiation of \(A_i(y_i)=z_i\) shows inductively
that the product of the first \(i\) derivatives clears the
denominators of \(d/dx\) on \(R_i\). The last derivative cancels
when differentiating \(y_i\), and the earlier product already
clears denominators on \(R_{i-1}\). The entire extension over
\(k(x)\) is separable because its steps are separable.
The true product and the full-fibre transforms above provide
the remaining hypotheses of Proposition~\ref{prop:allroots}.

\Needspace{14\baselineskip}
\begin{corollary}[Decoding rational-bottom P4 towers]
\label{cor:gfft}
Let the tower start at \(k(x)\) and satisfy P4 at each step.
Suppose the explicit relations and the coordinates of the
complete split evaluation fibres are given as in
Section~\ref{sec:gfft}. Assume \(g=O(n)\) and \(0\le m<n\).
\begin{enumerate}
\item If \(\tau_g=\lfloor(n-m-g-1)/2\rfloor\ge0\), then for a
received word with \(e\le\tau_g\) errors, unique decoding to
the power-coordinate message costs \(\softO((e+1)n)\) in
expectation, including a deterministic \(\softO(n)\)
exact quotient stage.
\item If \(\log|k|\) is polylogarithmic in \(n\) and
\((s,\ell,B,\tau)\) satisfies \eqref{eq:GS}, then list decoding
returns all messages within \(\tau\) in the same coordinates.
Writing \(e\) for the distance to the code, the expected
interpolation cost is \(\softO(\poly(s,\ell)(e+1)n)\) and the
expected all-root and distance-filtering cost is
\(\softO(\poly(s,\ell)n)\).
\end{enumerate}
With the stated subgroup norm data, the output can be converted
to the adapted GFFT basis within the same bounds.
\end{corollary}

\begin{proof}
Use the full evaluation box, the split-fibre multiplier and
Proposition~\ref{prop:quotient} in Theorem~\ref{thm:unique}.
For list decoding, the Hermite transforms furnish the
interfaces of Theorem~\ref{thm:list}, and the regularized
derivative and one complete split fibre give
Proposition~\ref{prop:allroots}. Here \(\mu\le n\), \(B<sn\),
and evaluating the at most \(\ell\) message candidates costs
\(\softO(\ell n)\). The change of output basis was described
in Section~\ref{sec:gfft-u}.
\end{proof}

The corollaries charge arithmetic on the given curve and fibres.
At fixed \(s,\ell\) the entire decoder has expected cost
\(\softO((e+1)n)\), in particular quasi-linear cost at bounded
\(e\) and a quasi-quadratic bound at \(e=\Theta(n)\).

\begin{remark}
The Hermitian curve \(y^q+y=x^{q+1}\) over \(\mathbb F_{q^2}\)
is an example common to both applications. For \(q=4\),
take all \(64\) affine evaluation points and \(m=12\).
The unique decoder guarantees \(\tau_g=22\).
Taking \(s=2,\ell=4,B=68\) gives
\(\sum_j\dim L_{68-12j}=195>192\), and \(68<2(64-29)\).
Thus list decoding is guaranteed at radius \(29\) for these parameters.
\end{remark}

\begin{remark}[A two-step tower over \(\mathbb F_{13}\)]
\label{rem:two-step}
Take
\[
F_0=\mathbb F_{13}(x),\qquad
F_1=F_0(y),\quad y^2=x^3+1,\qquad
F_2=F_1(z),\quad z^2=y+x .
\]
Both extensions are quadratic with sign conjugation.
The first radicand is square-free and has pole order \(3\) at
infinity. On the first curve \(x,y\) have pole orders \(2,3\),
so \(y+x\) has pole order \(3\) there. Its zeros lie over
the roots of \(X^3-X^2+1\), which is square-free in
characteristic \(13\). At such a point \(y=-x\) and
\(y-x=-2x\ne0\). The identity
\((y+x)(y-x)=x^3-x^2+1\) and \(y\ne0\) show that the
zeros of \(y+x\) are simple. Thus in both steps the odd
pole order gives total ramification at infinity. At finite
places the quadratic equation is either \'{e}tale at a unit
radicand or Eisenstein at a simple zero, giving the required
power integral basis. This verifies P4 in both steps.

Use the full fibres at \(x=0,6\). At \(x=0\), \(y=\pm1\)
and the two values of \(y+x\) are \(1,12\). At \(x=6\),
\(y=\pm3\) and the two values of \(y+x\) are \(9,3\).
These four radicands are nonzero squares in \(\mathbb F_{13}\),
so the two abscissas give \(n=8\). At the top, \(x\) has pole
order \(4\) and the power channels \(1,z,y,yz\) have weights
\(0,3,6,9\), giving \(g=3\) by \(W_0=2g+\mu-1\).
For \(m=3\), the choice \(s=4,\ell=5,B=23\) gives
\[
\sum_{j=0}^5\dim L_{23-3j}=81
   >8\binom{5}{2}=80,\qquad 23<4(8-2).
\]
Corollary~\ref{cor:gfft} therefore guarantees complete list
decoding at radius \(2\).
\end{remark}

\end{document}